\documentclass[twocolumn,english,pra,showpacs,superscriptaddress,longbibliography]{revtex4-1}
\usepackage{amsfonts}
\usepackage{amsmath}
\usepackage{graphics}
\usepackage{amssymb}
\usepackage[colorlinks, citecolor=blue,linkcolor=red]{hyperref}
\usepackage{color}
\usepackage{hyperref}
\usepackage{booktabs}
\usepackage{textcomp}
\usepackage[rightcaption]{sidecap}
\usepackage{subfigure}
\usepackage{float,csquotes,mathtools}
\usepackage[rightcaption]{sidecap}
\usepackage{graphicx}
\usepackage{lipsum}

\begin{document}
\title{Kerr-Enhanced Goos--H\"{a}nchen Shift and Photonic Spin Hall Effect in a Cavity Optomechanical System}
\author{Shah Fahad}
\affiliation{Department of Physics, Zhejiang Normal University, Jinhua, Zhejiang 321004, China}
\author{Gao Xianlong}
\email {gaoxl@zjnu.edu.cn}\affiliation{Department of Physics, Zhejiang Normal University, Jinhua, Zhejiang 321004, China}

\setlength{\parskip}{0pt}
\setlength{\belowcaptionskip}{-10pt}
\begin{abstract} 
We theoretically investigate how an intracavity Kerr medium modifies the Goos--H\"anchen shift and the photonic spin Hall effect of a Gaussian probe beam reflected from an optomechanical cavity. Using the effective optical susceptibility of the cavity, we calculate the Fresnel reflection coefficients with a transfer-matrix method. We obtain the longitudinal shift from the angular derivative of the reflection phase and the spin-dependent transverse shifts from the angular spectrum of the reflected beam. For the same set of optomechanical parameters, Kerr nonlinearity enhances both shifts: it steepens the angular dependence of the reflection phase and increases the contrast between the $s$- and $p$-polarized reflection amplitudes. Increasing the Kerr coefficient enhances the magnitudes of both longitudinal and transverse shifts while leaving the angular positions of their principal extrema nearly unchanged. Furthermore, the GHS can be tuned through the mechanical frequency and driving power, while the PSHE can be tailored by adjusting the incident beam waist. These findings establish Kerr nonlinearity as an effective approach for enhancing and controlling optical beam shifts, offering a route toward tunable beam manipulation in nonlinear cavity-based photonic systems.
\end{abstract}
\date{\today}
\maketitle
\section{Introduction}
The Kerr effect is a third-order nonlinear light--matter interaction in dispersive media~\cite{Shen1984}. In Fabry--Pérot cavities, radiation-pressure-mediated interactions can also induce an effective Kerr nonlinearity through the coupling between the intracavity field and a movable mirror~\cite{Meystre1985, Mancini1994, Gong2009}. Furthermore, within the Born--Oppenheimer approximation, such a cavity acquires an effective Kerr nonlinearity even in the vacuum state~\cite{Gong2009}. Huang and Chen investigated Fano resonances and optical amplification in a quadratically coupled optomechanical cavity containing a Kerr nonlinear medium~\cite{Huang2020}. Kerr-induced enhancement of the optical spring constant has also been experimentally demonstrated in a Fabry--Pérot cavity containing a nonlinear optical crystal~\cite{Otabe2024}. More recently, a hybrid cavity optomechanical (COM) system incorporating qubit--oscillator coupling and Kerr nonlinearity was shown to offer enhanced measurement sensitivity~\cite{ZhuYingJian2026}. These theoretical and experimental studies demonstrate the potential of Kerr nonlinearity to enhance and modify the optical response of cavity-based systems. 

The Goos--H\"{a}nchen shift (GHS) refers to the lateral displacement of a reflected beam at an interface under total internal reflection~\cite{Picht-1929, Goos-1947}. Artmann's stationary-phase formulation established its theoretical foundation~\cite{Artmann-1948}. Since then, the GHS has been extensively investigated in optical cavities containing coherent atomic media~\cite{Wang_2008,  Zia_2010_Coherent,  Ziauddin2015}, as well as in COM systems~\cite{Muhib-PRA, Anwar-PRA, Fahad2026CTP}. Recently, the GHS has been explored in cavity magnomechanics~\cite{waseem_Goos_2024,fahad2025, MUNIR2026, Shuting2026, fahad2026Non}, polariton optomechanics~\cite{Fahad2026}, cavity optomagnonics~\cite{Deng2026}, and graphene-based nanocavity~\cite{XIONG2026}, demonstrating the versatility of cavity-based platforms for manipulating reflected-beam displacement.

In parallel, Kerr nonlinearity has been exploited to manipulate and enhance the GHS in various optical systems, including intracavity Raman-gain systems~\cite{Abbas2014}, quantum-dot media~\cite{Abbas2016, Abbas2017}, four-level atomic systems~\cite{AHMAD2022}, and Kerr nonlinear slab waveguides~\cite{Cai2026}. Most recently, Kerr nonlinearity has also been investigated in cavity magnomechanics, where magnon Kerr effects enable magnetic-field-orientation control of the GHS~\cite{Shen2026MagneticGHS}.

The photonic spin Hall effect (PSHE) manifests as a spin-dependent transverse spatial separation of photons arising from spin–orbit coupling~\cite{Onoda_2024,kim_2023spin}. For a linearly polarized beam, this effect produces opposite transverse shifts of its right- and left-circularly polarized components. The PSHE is the photonic analogue of the electronic spin Hall effect: the refractive-index gradient and photon spin play roles analogous to the electric potential and the electron spin, respectively~\cite{Bliokh_2006,hosten_2008}. Historically associated with the Imbert–Fedorov displacement~\cite{Imbert_1972, Fedorov_2013}, the PSHE has been extensively investigated in diverse optical and physical systems, including metamaterials~\cite{yin_2013_photonic}, semiconductors~\cite{Menard:09}, topological insulators~\cite{SHAH_2022_surface}, graphene heterostructures~\cite{zhou_2012_identifying, Cai_2017}, plasmonic resonators~\cite{Luca_2012, Zhou_2016_Enhaced, Tan_2016}, closed-loop $\Lambda$-type atomic systems~\cite{Waseem2026}, gain-assisted atomic media~\cite{WaseemGain2024} and gravitational fields~\cite{Gosselin_2007}.  More recently, the PSHE has been explored in atomic-ensemble-based COM~\cite{Munir2025Atom}, exciton-optomechanics~\cite{Wahab2026},  cavity magnomechanics~\cite{Muqddar_PRA, MUNIR_2025, fahad2025PSHE}, and molecular COM systems~\cite{Akhtar2026}. Despite growing interest in beam shifts in optomechanical systems, the effects of an optical Kerr medium on both the GHS and PSHE in a single COM system remain largely unexplored. This motivates our investigation of Kerr-assisted enhancement and control of both shifts.

In this work, we consider a COM system comprising an optical Kerr medium, a cavity mode, and a mechanical resonator. Both the GHS and PSHE are investigated using the same set of experimentally feasible parameters. We employ the transfer-matrix method to calculate the Fresnel reflection coefficients. The GHS is evaluated from the angular derivative of the reflection phase within the stationary-phase approximation, whereas the PSHE is calculated from the spin-dependent transverse displacement of the reflected Gaussian probe beam using the angular-spectrum formalism. By comparing the linear and Kerr-nonlinear regimes, we demonstrate that Kerr nonlinearity enhances both the longitudinal and transverse beam shifts by modifying the optical response and reflection characteristics. We further investigate how the Kerr coefficient, mechanical resonance frequency, driving power, and incident beam waist influence the magnitude of both shifts.

The remainder of this paper is organized as follows. Section II develops the theoretical framework of the proposed system, including (A) the Hamiltonian of the COM system incorporating a Kerr medium, (B) the drift matrix and stability analysis, (C) the effective optical susceptibility, (D) the Fresnel reflection coefficients, (E) the formulation of the GHS using the stationary-phase approximation, and (F) the theoretical description of the PSHE. Section III presents the main results, comparing the linear and Kerr-nonlinear regimes for (A) the output probe-field spectra, (B) the GHS, and (C) the PSHE. Finally, Section IV concludes the paper.
\section{System and Mathematical Model}
\subsection{System and Hamiltonian}
\begin{figure}[H]
\includegraphics[width=0.95\linewidth]{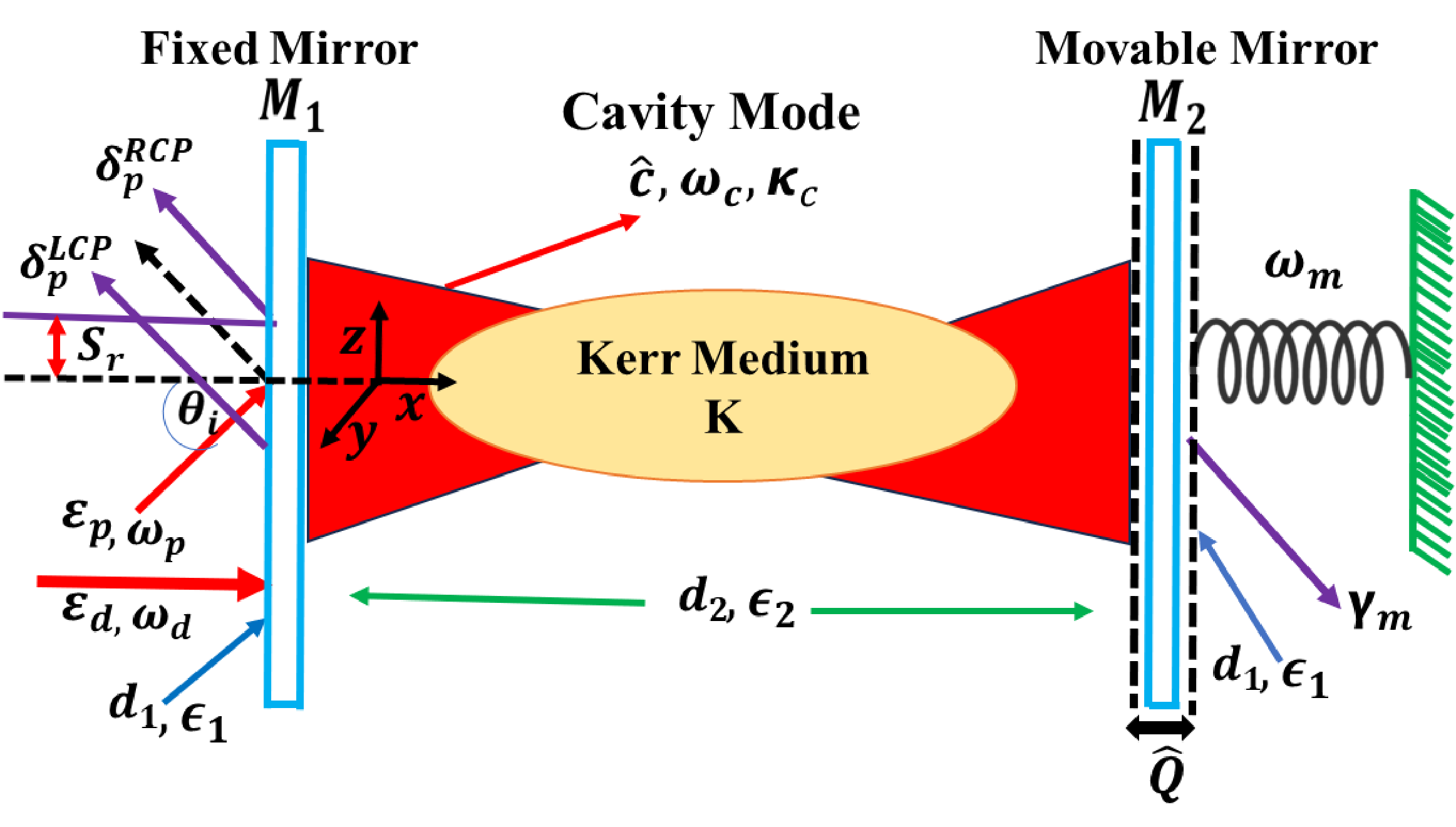}
\caption{Schematic illustration of a Kerr-based COM system, comprising an optical Kerr medium ($K$), a cavity mode ($\hat{c}$, frequency $\omega_{c}$, decay rate $\kappa_c$), and a mechanical oscillator (frequency $\omega_{m}$, damping rate $\gamma_m$). The cavity is bounded by two non-magnetic mirrors, a fixed mirror ($M_1$) and a movable mirror ($M_2$). A drive field (amplitude $\varepsilon_{d}$, frequency $\omega_{d}$) is applied to the cavity. A probe field (frequency $\omega_{p}$, amplitude $\varepsilon_{p}$) is incident on mirror $M_1$ at an incident angle $\theta_i$. The lateral displacement of the probe field is represented by $S_r$. When spin-dependent splitting of the probe field occurs, the reflected transverse shifts $\delta^{\mathrm{RCP/LCP}}_p$ for the right- and left-circular components are measured.}
\label{fig1}
\end{figure}
We consider a COM system in which an optical cavity mode $\hat{c}$ (frequency $\omega_c$, decay rate $\kappa_c$) is coupled to a mechanical oscillator (frequency $\omega_m$, damping rate $\gamma_m$), with an optical Kerr medium $K$ embedded in the cavity, as illustrated in Fig.~\ref{fig1}. The cavity mode is driven by a strong drive field and a weak probe field, with amplitudes $\varepsilon_d=\sqrt{2P_d\kappa_c/\hbar\omega_d}$ and $\varepsilon_p=\sqrt{2P_p\kappa_c/\hbar\omega_p}$, respectively. Here, $P_d$ ($P_p$) and $\omega_d$ ($\omega_p$) denote the power and frequency of the drive (probe) field. The cavity consists of two nonmagnetic mirrors of thickness $d_1$ and permittivity $\epsilon_1$: a partially reflecting fixed mirror $M_1$ and a perfectly reflecting movable mirror $M_2$. The mirrors are separated by a distance $d_2$, forming an optical cavity that encloses the Kerr medium, characterized by an effective permittivity $\epsilon_2$.

In the frame rotating at the driving-field frequency $\omega_d$, the system Hamiltonian is given by
\begin{equation}
\begin{aligned}\hat{H}=&\hbar \Delta_c \hat{c}^{\dagger}\hat{c}+\hbar K \hat{c}^{\dagger 2}\hat{c}^{2}
+\frac{1}{2}\hbar \omega_m\left(\hat{P}^2 + \hat{Q}^2\right) + \hbar g\hat{c}^{\dagger}\hat{c}\hat{Q}\\& + i\hbar\varepsilon_d
\left(\hat{c}^{\dagger}-\hat{c}\right)+i\hbar\varepsilon_p \left(\hat{c}^{\dagger}e^{-i\delta t}-\hat{c}e^{i\delta t}\right),
\end{aligned}
\label{Hamiltonian}
\end{equation}
where $\hat{c}^\dagger$ ($\hat{c}$) denotes the bosonic creation (annihilation) operator, and $\hat{Q}$ ($\hat{P}$) denote the mechanical position (momentum) operators, satisfying $[\hat{P},\hat{Q}]=-i$. Here, $\Delta_c=\omega_c-\omega_d$ ($\delta=\omega_{p}-\omega_{d}$) represents the cavity-drive (probe–drive) detuning, $g$ is the single-photon optomechanical coupling rate, and $K$ is the Kerr nonlinear coefficient. The system dynamics are governed by the Heisenberg equations of motion:
\begin{equation}
\dot{\hat{\mathcal{O}}}=\frac{i}{\hbar}[\hat{H},\hat{\mathcal{O}}]-\Gamma \hat{\mathcal{O}} +\mathcal{N}.
\end{equation}
Here, $\hat{\mathcal{O}}\in\{\hat{c},\hat{Q},\hat{P}\}$, $\Gamma$ denotes the corresponding damping rate, and $\mathcal{N}$ represents the associated vacuum and Brownian noise terms. The equations of motion are:
\begin{equation}
\begin{aligned}
\dot{\hat{c}}&=-\left(i\Delta_c + \kappa_c\right)\hat{c}- ig\hat{c}\hat{Q} -2iK \hat{c}^{\dagger}\hat{c}\hat{c} + \varepsilon_d \\&+ \varepsilon_p e^{-i\delta t} +\sqrt{2\kappa_c}\,\hat{c}_{\mathrm{in}},\\
\dot{\hat{Q}}&=\omega_m \hat{P},\\
\dot{\hat{P}}&=-\omega_m\hat{Q}-g\hat{c}^{\dagger}\hat{c}-\gamma_m \hat{P}+\sqrt{\gamma_{m}}\,({\hat{F}_{\mathrm{ext}}+\hat{f}_{\mathrm{th}}}).
\end{aligned}
\label{EQOM}
\end{equation}
where $\kappa_c$ ($\gamma_m$) is the cavity decay (mechanical damping) rate, $\hat{c}_{\mathrm{in}}$ is the input vacuum noise operator, and $\hat{F}_{\mathrm{ext}}$ ($\hat{f}_{\mathrm{th}}$) represents the external (thermal) noise force. By taking the expectation values of the system operators, $\mathcal{O}(t)\equiv\langle\hat{\mathcal{O}}(t)\rangle$, where $\mathcal{O}=c, Q, P $~\cite{Xiong2015, Fahad2026CTP}, and noting that the noise operators have zero mean, Eq.~(\ref{EQOM}) reduces to the semiclassical equations of motion:
\begin{equation}
\begin{aligned}
\dot{c}&=-\left(i\Delta_c + \kappa_c\right)c- igcQ -2iK c^{\ast}c c + \varepsilon_d + \varepsilon_p e^{-i\delta t},\\
\dot{Q}&=\omega_m P,\\
\dot{P}&=-\omega_m Q-gc^{\ast}c-\gamma_m P.
\end{aligned}
\label{EQOMS}
\end{equation}
To investigate the probe response, we decompose the system operators into their steady-state mean values and small fluctuations, $\mathcal{O}=\mathcal{O}_s+\delta\mathcal{O}$, where $\mathcal{O}=c,Q,P$. By imposing the steady-state conditions $\dot{c}=\dot{Q}=\dot{P}=0$ in Eq.~(\ref{EQOMS}), we obtain
\begin{equation}
\begin{aligned}
c_s&=\frac{\varepsilon_d}{\kappa_c+i\left(\Delta_c + gQ_s+2K n_s\right)},\\
Q_s&=-\frac{gn_s}{\omega_m},\\
P_s&=0.
\end{aligned}
\label{steady states}
\end{equation}
The steady-state photon number, $n_s=|c_s|^2$, satisfies
\begin{equation}
n_s\left[\kappa_c^2 + \left(\Delta_c-\frac{g^2 n_s}{\omega_m} + 2Kn_s\right)^2\right]=\varepsilon_d^2.
\label{steady_photon_number}
\end{equation}
The linearized equations of motion are given by
\begin{equation}
\begin{aligned}
\delta \dot c&=-\left(i\Delta + \kappa_c\right)\delta c - igc_s\delta Q -2iK c_s^2 \delta c^\ast
+\varepsilon_p e^{-i\delta t},\\
\delta \dot Q&=\omega_m \delta P,\\
\delta \dot P&=- \omega_m\delta Q - g(c_s^\ast\delta c + c_s\delta c^\ast)-\gamma_m \delta P.
\end{aligned}\label{LEOM}
\end{equation}
Here, the effective detuning is $\Delta=\Delta_c + gQ_s+4K n_s$.
\begin{figure*}
\centering
\includegraphics[width=0.98\linewidth]{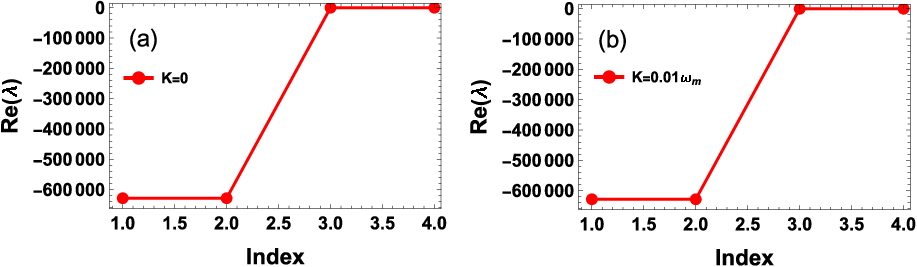}
\caption{Real parts of the eigenvalues ($\operatorname{Re}(\lambda)$) versus eigenvalue index for (a) $K=0$ and (b) $K=0.01\omega_m$. Fixed parameters are: $\omega_m/2\pi=10~\mathrm{MHz}$, $\lambda=1550~\mathrm{nm}$, $\kappa_c=0.01\omega_m$, $g=10^{-4}\omega_m$, $\gamma_m=10^{-6}\omega_m$, $\Delta_c=15\omega_m$, and $P_d=2\mathrm{mW}$.}
\label{fig2}
\end{figure*}
\subsection{Drift Matrix and Stability Analysis}
To analyze the dynamical stability of the linearized system, we introduce the optical quadratures
$\delta c=\frac{\delta X+i\delta Y}{\sqrt{2}},
\quad \delta c^\ast=\frac{\delta X-i\delta Y}{\sqrt{2}}$,
where $\delta X$ and $\delta Y$ represent the amplitude and phase fluctuations of the optical field, respectively. Similarly, the steady-state optical amplitude is expressed as $c_s=\frac{X_s +iY_s}{\sqrt{2}},\quad c_s^\ast=\frac{X_s-iY_s}{\sqrt{2}}$,
with $X_s=(c_s + c_s^\ast)/\sqrt{2}$ and $Y_s=i(c_s^\ast-c_s)/\sqrt{2}$. By substituting these representations into the linearized equations, we obtain
\begin{equation}
\begin{aligned}
\delta\dot X&=gY_s\delta Q +\left(-\kappa_c + 2K X_sY_s\right)\delta X +\left[\Delta - K(X_s^2-Y_s^2)\right]\delta Y,\\
\delta\dot Y&=-gX_s\delta Q -\left[\Delta + K(X_s^2-Y_s^2)\right]\delta X -\left(\kappa_c + 2K X_sY_s\right)\delta Y,\\
\delta \dot Q&=\omega_m \delta P,\\
\delta\dot P&=-\omega_m\delta Q -\gamma_m\delta P - gX_s\delta X-gY_s\delta Y.
\end{aligned}
\end{equation}
With the fluctuation vector defined as $\mathbf{u}=(\delta Q,\delta P,\delta X,\delta Y)^{\mathsf{T}}$, the linearized dynamics take the matrix form
\begin{equation}
\dot{\mathbf{u}}=\mathbf{A}\mathbf{u},
\end{equation}
where \(\mathbf{A}\) is the drift matrix.
\begin{widetext}
\begin{equation}
\mathbf{A}=
\begin{pmatrix}
0 & \omega_m & 0 & 0\\ -\omega_m & -\gamma_m & -gX_s & -gY_s\\
gY_s & 0 & -\kappa_c + 2K X_sY_s & \Delta - K(X_s^2-Y_s^2)\\
-gX_s & 0 & -\Delta - K(X_s^2-Y_s^2) &-\kappa_c - 2K X_sY_s
\end{pmatrix}.
\label{eq:drift_matrix}
\end{equation}
\end{widetext}
The steady state is asymptotically stable if all eigenvalues $\lambda_j$ of the matrix $\mathbf{A}$ satisfy $\operatorname{Re}(\lambda_j)<0$~\cite{Routh-Hurwitz1987}. As shown in Figs.~\ref{fig2}(a) and (b), this condition is satisfied for both $K=0$ and $K=0.01\omega_m$, confirming that the system remains dynamically stable. For each value of $K$, $n_s$ is determined from Eq.~(\ref{steady_photon_number}) by selecting the nonnegative real root that satisfies the stability criterion; this root is consistently used throughout the numerical calculations. Furthermore, we take $K$ to be two orders of magnitude smaller than $\omega_m$, consistent with values reported for cavity systems~\cite{ZhuYingJian2026, Bothner2022}.
\subsection{Effective Optical Susceptibility}
To solve the linearized equations (~\ref{LEOM}), we adopt the standard harmonic ansatz for the fluctuations $\delta{\mathcal{O}}=\delta\mathcal{O}_1 e^{-i\delta t} + \delta \mathcal{O}_2 e^{i\delta t} \ ( \mathcal{O}=c,Q)$, which yields the following coupled equations:
\begin{widetext}
\begin{equation}
\begin{aligned}
&\left[\kappa_c + i(\Delta-\delta)-i g^2\omega_m n_s\chi_m\right]\delta c_1 + i c_s^2\left[2K-g^2\omega_m\chi_m\right]\delta c^\ast_2=\varepsilon_p,\\&-i(c_s^\ast)^2 \left[2K-g^2\omega_m\chi_m\right]\delta c_1 +\left[\kappa_c-i(\Delta+\delta) +i g^2\omega_m n_s\chi_m\right]\delta c^\ast_2=0.
\end{aligned}
\label{coupled_conjugate}
\end{equation}
\text{where} $\chi_m=\frac{1}{\omega_m^2 - \delta^2 - i\gamma_m\delta }$. By solving the coupled equations, we obtain the first-order sideband amplitude $\delta c_1$ as
\begin{equation}
\delta c_1=\frac{\varepsilon_p}{\begin{aligned}
& \left[\kappa_c+i(\Delta-\delta)-\frac{i g^2\omega_m n_s}
{\omega_m^2 -\delta^2-i\gamma_m\delta}\right]-\frac{n_s^2\left[2K-\dfrac{g^2\omega_m}{\omega_m^2-\delta^2-i\gamma_m\delta} \right]^2}{\kappa_c-i(\Delta+\delta)+\dfrac{i g^2\omega_m n_s}{\omega_m^2 -\delta^2-i\gamma_m\delta}}
\end{aligned}},
\end{equation}
\end{widetext}
where $\delta c_2$ describes the four-wave-mixing-induced idler field generated through the interaction between the strong driving field and the weak probe. This field oscillates at the conjugate frequency $2\omega_d-\omega_p$, distinct from the probe frequency $\omega_p$. Using the input–output formalism~\cite{Agarwal2010, Shuting2026, Gardiner1985}, the effective optical susceptibility $\chi_{\mathrm{eff}}$ is defined through the output field of the weak probe~\cite{waseem_Goos_2024, Deng2026, Fahad2026} as
\begin{equation}
\chi_{\mathrm{eff}}\equiv E_T = \frac{\kappa_c \delta c_1}{\varepsilon_p},
\end{equation}
\begin{widetext}
\begin{equation}
\chi_{\mathrm{eff}}=\frac{\kappa_c}{\begin{aligned}
&\left[\kappa_c+i(\Delta-\delta)-\frac{i g^{2}\omega_m n_s}
{\omega_m^{2}-\delta^{2}-i\gamma_m\delta}\right] -
\frac{n_s^{2}\left[2K-\frac{g^{2}\omega_m}
{\omega_m^{2} -\delta^{2} -i\gamma_m\delta}\right]^{2}}{\displaystyle\kappa_c-i(\Delta+\delta)
+\frac{i g^{2}\omega_m n_s}{\omega_m^{2} -\delta^{2}
-i\gamma_m\delta}}
\end{aligned}}.
\end{equation}
\end{widetext}
Here, $\chi_{\mathrm{eff}}=\chi_r+i\chi_i$ is complex, with $\chi_r$ ($\chi_i$) denoting its real (imaginary) part and describing the absorptive (dispersive) response of the probe field. Thus, $\chi_{\mathrm{eff}}$ characterizes the overall optical response of the intracavity system.
\subsection{Fresnel Reflection Coefficients}
The TE- ($r^s$) and TM-polarized ($r^p$) Fresnel reflection coefficients are calculated using the transfer matrix method. For the effective three-layer cavity structure, the overall transfer matrix is given by
\begin{widetext}
\begin{equation}
\mathcal{M}^{s,p}_{j}(\theta_{i},\omega_{p},d_{j})=
{\begin{pmatrix}
\cos[{\eta_{j}k\cos{(\theta_{j})}d_{j}]}  & i\alpha^{s,p}_{j}\sin[{\eta_{j}k\cos{(\theta_{j})}d_{j}]}/[\eta_{j}\cos{(\theta_{j})}] \\
i\,\eta_{j}\cos(\theta_{j})\sin{[{\eta_{j}k\cos{(\theta_{j})}d_{j}]}}/\alpha^{s,p}_{j} & \cos[{\eta_{j}k\cos{(\theta_{j})}d_{j}]}\label{transfer matrix}
\end{pmatrix}},
\end{equation}
\end{widetext}
where $k=\omega_p/c$ is the probe-field vacuum wavenumber and $c$ is the speed of light. The refraction angle $\theta_j$ in the $j$-th layer follows Snell's law: $\eta_i\sin\theta_i=\eta_j\sin\theta_j$, where $\theta_i$ is the angle of incidence. For layers $j=1,2$, $\eta_j$ and $d_j$ denote the refractive index and thickness, respectively. The polarization-specific parameters are $\alpha_j^s=\mu_j=1$ for TE and $\alpha_j^p=\epsilon_j$ for TM mode (with $\mu_j\simeq 1$ for the nonmagnetic layers). The cavity transfer matrix is then given by
\begin{widetext}
\begin{equation}
\mathcal{T}^{s,p}(\theta_{i},\omega_{p}) = \mathcal{M}_1^{s,p}(\theta_{i},\omega_{p},d_1) \mathcal{M}_2^{s,p}(\theta_{i},\omega_{p},d_2) \mathcal{M}_1^{s,p}(\theta_{i},\omega_{p},d_1)=\begin{pmatrix}
\mathcal{T}^{s,p}_{11} & \mathcal{T}^{s,p}_{12} \\
\mathcal{T}^{s,p}_{21} & \mathcal{T}^{s,p}_{22}
\end{pmatrix},
\end{equation}
\end{widetext}
where $\mathcal{M}_j^{s,p}(\theta_i,\omega_p,d_j)$ represents the transfer matrix of the $j$-th layer, with $s$ and $p$ denoting TE and TM polarizations, respectively. The corresponding Fresnel reflection coefficients are expressed as~\cite{Saeed_Asiri_Controlling} 
\begin{equation}
r^{s,p}(\theta_{i},\omega_{p}) =\frac{\cos{\theta}(\mathcal{T}^{s,p}_{22}-\mathcal{T}^{s,p}_{11})-(\cos^2{\theta} \mathcal{T}_{12}^{s,p}-\mathcal{T}_{21}^{s,p})}{\cos{\theta}(\mathcal{T}_{22} + \mathcal{T}_{11})-(\cos^2{\theta} \mathcal{T}_{12}^{s,p} + \mathcal{T}_{21}^{s,p})}.\label{RC}
\end{equation}
Here, $\mathcal{T}_{ij}^{s,p}$ ($i,j=1,2$) denote the matrix elements of $\mathcal{T}^{s,p}(\theta_i,\omega_p)$. As evident from Eq.~(\ref{RC}), the Fresnel reflection coefficients are governed by the effective intracavity permittivity $\epsilon_2=1+\chi_{\mathrm{eff}}$, which can be tuned through $\chi_{\mathrm{eff}}$. These coefficients determine both the lateral and spin-dependent transverse shifts.
\subsection{Goos–H\"{a}nchen Shift}
We analyze the GHS $S_r$ of the reflected probe field at $M_1$ within the stationary-phase approximation. This shift arises from the angular dependence of the reflection phase and describes the lateral displacement of the reflected probe beam. The analysis assumes a well-collimated probe beam with a narrow angular spectrum. Under this approximation, the GHS is given by~\cite{Artmann-1948, Li-2003PRL}
\begin{equation}
S_{r} = -\frac{\lambda}{2\pi} \frac{d\phi_{r}}{d\theta_{i}}.
\label{phase}
\end{equation}
Here, $\lambda$ denotes the probe wavelength, while $\phi_r$ represents the phase of the TE-polarized reflection coefficient $r^s$. The explicit expression for the GHS is~\cite{Wang2005, Zia_2010_Coherent}
\begin{equation}
S_{r} = -\frac{\lambda}{2\pi} \frac{1}{|r^s|^2}
\left\{\operatorname{Re}[r^s] \frac{d \operatorname{Im}[r^s]}{d\theta_{i}}\right.
\left. - \operatorname{Im}[r^s] \frac{d \operatorname{Re}[r^s]}{d\theta_{i}}
\right\}.
\label{GHS} 
\end{equation}
\begin{figure*}
\includegraphics[width=0.9\linewidth]{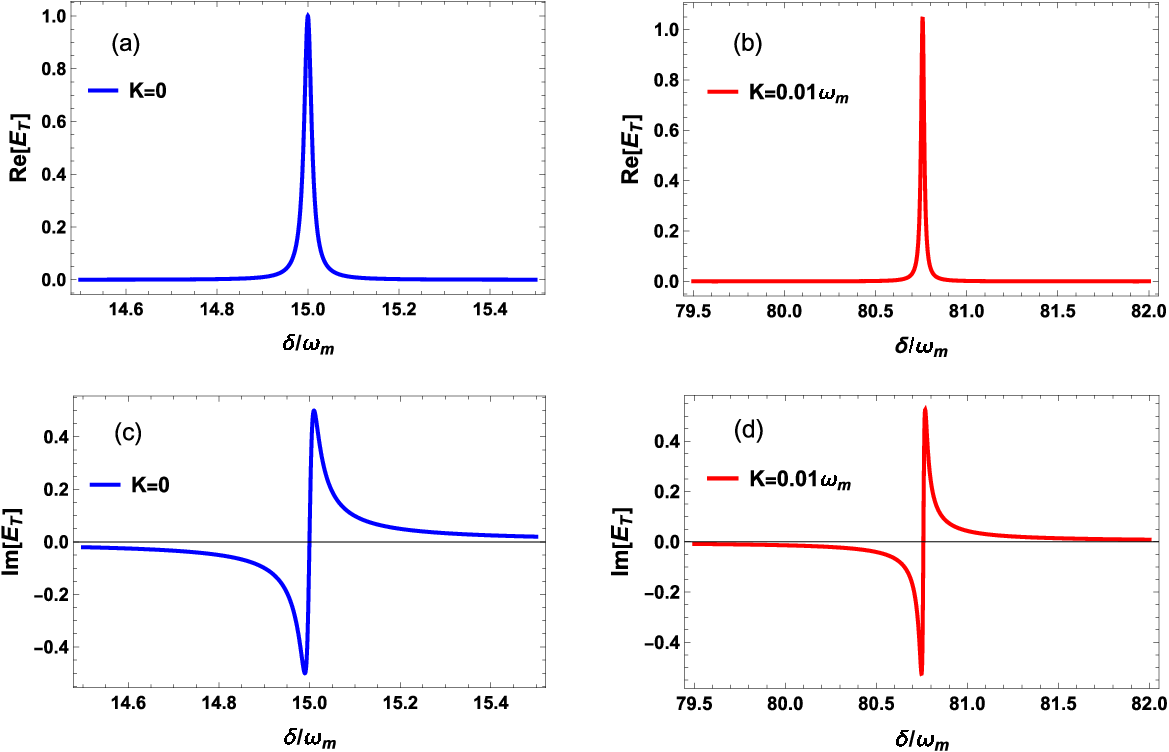}
\caption{(a,b) Absorption ($\operatorname{Re}[E_T]$) and (c,d) dispersion spectra ($\operatorname{Im}[E_T]$) of the output probe field versus the normalized probe–drive detuning $\delta/\omega_m$, shown for two Kerr nonlinearity strengths: $K = 0$ (blue curves, left column) and $K = 0.01\omega_m$ (red curves, right column). Fixed parameters are: $\omega_m/2\pi=10~\mathrm{MHz}$, $\kappa_c=0.01\omega_m$, $g=10^{-4}\omega_m$, $\gamma_m=10^{-6}\omega_m$, $\Delta_c=15\omega_m$, and $P_d=2\mathrm{mW}$.}
\label{fig3}
\end{figure*}
\subsection{Photonic Spin Hall Effect}
The angular spectrum of the Gaussian probe beam incident on the cavity interface is given by
\begin{equation}
\tilde{E}_i = \frac{\omega_{0}}{\sqrt{2\pi}} \exp\left(-\frac{\omega_0^2 (k_{ix}^2 + k_{iy}^2)}{4} \right),
\end{equation}
where $\omega_0$ represents the beam-waist radius, while $k_{ix}$ and $k_{iy}$ denote respectively the $x$ and $y$ components of~\cite{controlling-PSHE}. The reflected angular spectrum is determined using the Fresnel reflection coefficients ~\cite{PhysRevE_Bliokh, Luo_2011PRA, Xiang_2017}
\begin{equation}
\begin{pmatrix}
\tilde{E}^p_{r} \\
\tilde{E}^s_{r}
\end{pmatrix}=
\begin{pmatrix}
r^{p} & \frac{k_{r y }\cot\theta_{i}(r^{p} + r^{s})}{k} \\
- \frac{k_{r y}\cot\theta_{i}(r^{p} + r^{s})}{k} & r^{s}
\end{pmatrix}
\begin{pmatrix}
\tilde{E}^p_{i} \\
\tilde{E}^s_{i}
\end{pmatrix}.
\end{equation}
Here, $k_{ry}$ is the $y$-component of the reflected wave vector. The incident $p$- and $s$-polarized angular spectra are denoted by $\tilde{E}_i^p$ and $\tilde{E}_i^s$, respectively. For an incident $p$-polarized Gaussian probe field, the reflected field is decomposed into left- and right-circularly polarized components, $\mathbf{E}_{r+}^p$ and $\mathbf{E}_{r-}^p$, corresponding to transverse shifts  $\delta_p^\mathrm{LCP}$ and $\delta_p^\mathrm{RCP}$, respectively~\cite{Xiang_2017, controlling-PSHE}
\begin{widetext}
\begin{equation}
\begin{aligned}
\mathbf{E}^p_{r\pm}(x_{r},y_{r},z_{r}) &= \frac{(\mathbf{e}_{rx} \pm i\mathbf{e}_{ry})}{\sqrt{\pi} w_0} \frac{z_R}{z_{R} + iz_{r}} \exp(ik_{r} z_{r}) \exp\left[ -\frac{k}{2} \frac{x_r^2 + y_r^2}{z_{R} + iz_{r}} \right] \\
&\times \left[r^p - \frac{ix}{z_{R} + iz_{r}} \frac{\partial r^p}{\partial \theta_i} \pm \frac{y}{z_{R} + iz_r} (r^p + r^s) \pm \frac{ixy}{(z_{R} + iz_{r})^2} \left( \frac{\partial r^p}{\partial \theta_i} + \frac{\partial r^s}{\partial \theta_i} \right) \right].\label{reflected field}
\end{aligned}
\end{equation}
\end{widetext}
Here, $(x_r, y_r, z_r)$ denote the Cartesian coordinates of the reflected field, $\mathbf e_{rx}$ and $\mathbf e_{ry}$ are the $x$- and $y$-components, respectively, of the reflected-field polarization unit vector, and $z_R=kw_0^2/2$ is the Rayleigh length. Thus, the transverse displacements of the reflected probe field are given by
\begin{equation}
\delta^{\mathrm{RCP/LCP}}_{p} = \frac{\int y_r |E^p_{r\pm}(x_{r},y_{r},z_{r})|^2 dx_r dy_r}{\int |E^p_{r\pm}(x_{r},y_{r},z_{r})|^2 dx_r dy_r}.\label{Integralform}
\end{equation}
Substituting Eq.~(\ref{reflected field}) into Eq.~(\ref{Integralform}), we obtain the spin-resolved transverse components of the reflected field in the effective three-layer cavity structure as~\cite{Luo_2011PRA, Xiang_2017}
\begin{equation}
\delta^{\mathrm{RCP/LCP}}_{p} = \mp \frac{k_1 \omega_{0}^2 \text{Re}[1 + \frac{r^{s}}{r^{p}}]\cot\theta_{i}}{k_1^2\omega_{0}^2 +|\frac{\partial\ln r^{p} }{\partial\theta_{i}}|^2 + |(1 + \frac{r^{s}}{r^{p}})\cot \theta_{i}|^2}, \label{PSHE}
\end{equation}
where $k_1=\sqrt{\epsilon_1} k$ is the wavenumber in the incident medium, and $\epsilon_1$ is its relative permittivity.

\begin{figure}
\includegraphics[width=0.95\linewidth]{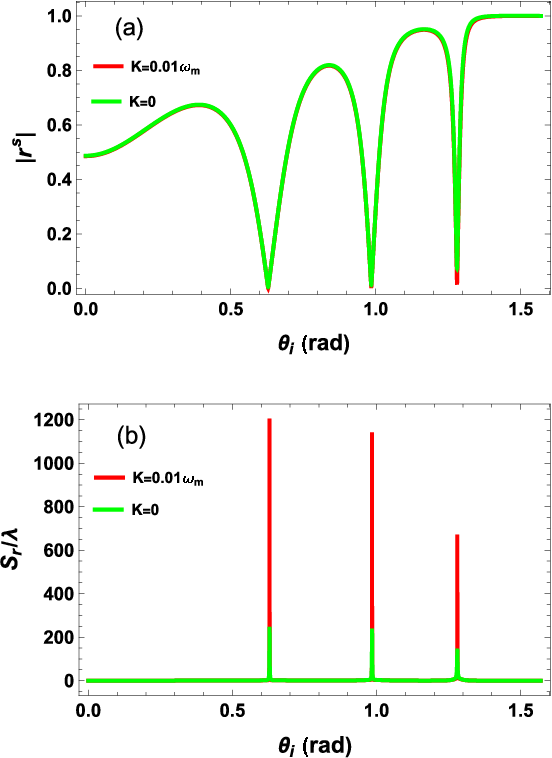}
\caption{(a) Reflection magnitude $|r^s|$ and (b) normalized GHS $S_r/\lambda$ versus probe incidence angle $\theta_i~(\mathrm{rad)}$ at zero probe–drive detuning ($\delta=0$) for $K=0$ and $K=0.01\omega_m$.  Fixed parameters: $\lambda=1550~\mathrm{nm}$, $\omega_m/2\pi=10~\mathrm{MHz}$, $g=10^{-4}\omega_m$, $\kappa_c=0.01\omega_m$, $\gamma_m=10^{-6}\omega_m$, $\Delta_c=15\omega_m$, $P_d=2~\mathrm{mW}$, $\epsilon_0=1$, $\epsilon_1=2.22$, $d_1=0.2~\mathrm{\mu m}$, and $d_2=3~\mathrm{\mu m}$.}
\label{fig4}
\end{figure}
\section{Results and Discussion}
In this section, we investigate the effects of Kerr nonlinearity on the output probe field, GHS, and PSHE by comparing the linear ($K=0$) and Kerr-nonlinear ($K=0.01\omega_m$) regimes using experimentally feasible parameters~\cite{Safavi-Naeini2010}: $\lambda=1550~\mathrm{nm}$, $\omega_m/2\pi=10~\mathrm{MHz}$, $g=10^{-4}\omega_m$, $\kappa_c=0.01\omega_m$, $\gamma_m=10^{-6}\omega_m$, $\Delta_c=15\omega_m$, $P_d=2~\mathrm{mW}$, $\epsilon_0=1$, $\epsilon_1=2.22$, $d_1=0.2~\mathrm{\mu m}$, $d_2=3~\mathrm{\mu m}$, and $\omega_0=50\lambda$~\cite{Muqddar_PRA}.
\begin{figure}
\includegraphics[width=0.95\linewidth]{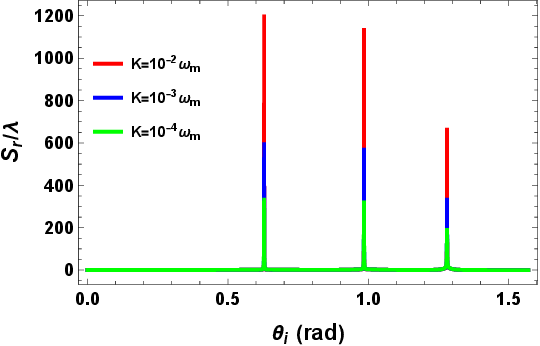}
\caption{Normalized GHS $S_r/\lambda$ as a function of probe incidence angle $\theta_i$ at zero probe detuning ($\delta=0$) for three Kerr coefficients: $K=10^{-4}\omega_m$, $10^{-3}\omega_m$, and $10^{-2}\omega_m$. All other parameters are as in Fig.~\ref{fig4}.}
\label{fig5}
\end{figure}
\subsection{Absorption and Dispersion Spectra With and Without Kerr Nonlinearity}
To elucidate how the internal dynamics of the COM system influence the GHS, we first examine its optical response. Specifically, we analyze the output probe field $E_T$, which determines the effective susceptibility and, consequently, the effective permittivity of the intracavity medium through $\epsilon_2=1+\chi_{\mathrm{eff}}$. This effective permittivity governs the reflection phase underlying the GHS.

Figures~\ref{fig3}(a) and (b) show the real part of the output probe field $\operatorname{Re}[E_T]$ as a function of the normalized probe detuning $\delta/\omega_m$ without ($K=0$) and with ($K=0.01\omega_m$) Kerr nonlinearity, respectively. Both spectra exhibit sharp, Lorentzian-like resonance profiles. However, the resonance position undergoes a pronounced shift toward higher normalized detuning in the presence of Kerr nonlinearity, moving from approximately $\delta/\omega_m=15$ for $K=0$ to $\delta/\omega_m=80.76$ for $K=0.01\omega_m$. This substantial shift highlights the significant role of Kerr nonlinearity in modifying the resonance condition of the output probe field. Figures~\ref{fig3}(c) and (d) show the corresponding imaginary parts $\operatorname{Im}[E_T]$, which exhibit characteristic dispersive profiles around their respective resonance positions. The dispersive response shifts consistently with the real-part resonance while retaining its characteristic spectral shape.

\subsection{GHS With and Without Kerr Nonlinearity}
\begin{figure*}
\centering
\includegraphics[width=0.98\linewidth]{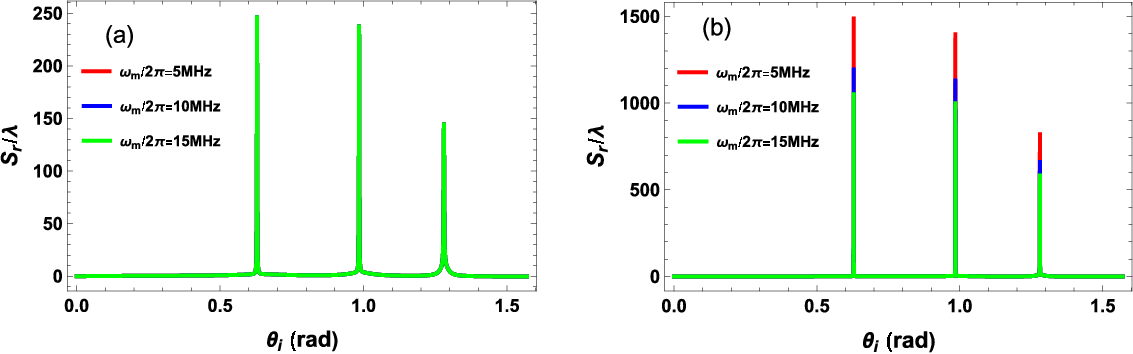}
\caption{Normalized GHS $S_r/\lambda$ versus probe incidence angle $\theta_i$ at zero probe detuning ($\delta=0$) for (a) $K=0$ and (b) $K=0.01\omega_m$, with three mechanical oscillator frequencies: $\omega_m/2\pi=5$, $10$, and $15~\mathrm{MHz}$. Other parameters are identical to those in Fig.~\ref{fig4}.}
\label{fig6}
\end{figure*}
\begin{figure*}
\centering
\includegraphics[width=0.98\linewidth]{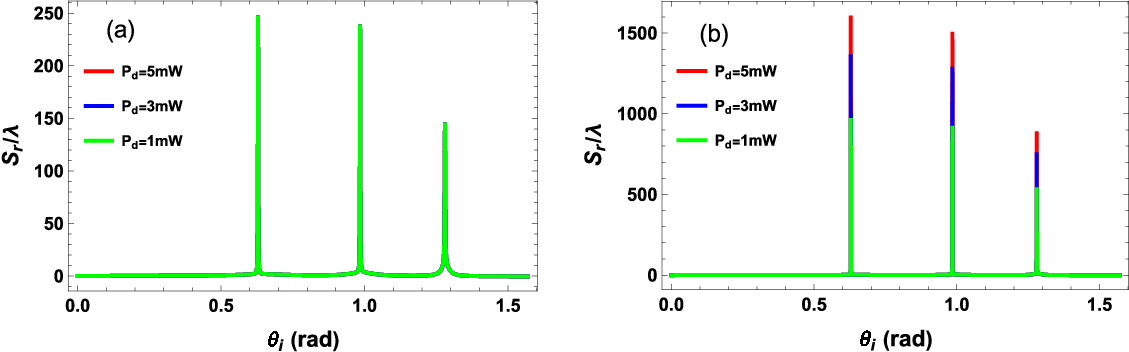}
\caption{Dependence of the normalized GHS $S_r/\lambda$ on the probe field incidence angle $\theta_i$ at zero probe detuning ($\delta=0$) for (a) $K=0$ and (b) $K=0.01\omega_m$, considering three drive field powers: $P_d=1$, $3$, and $5~\mathrm{mW}$. The remaining parameters are the same as in Fig.~\ref{fig4}.}
\label{fig7}
\end{figure*}

In this subsection, we investigate the GHS in the presence and absence of Kerr nonlinearity. By comparing the linear and Kerr-nonlinear regimes, we demonstrate how Kerr-induced modifications to the cavity response can enhance the lateral displacement of the reflected beam. We further examine the influence of key system parameters on the GHS, highlighting Kerr nonlinearity as an effective means of enhancing and controlling the beam shift.

From Eqs.~(\ref{phase}) and~(\ref{GHS}), the normalized GHS $S_r/\lambda$ is determined by the angular derivative $d\phi_r/d\theta_i$ of the reflection phase $\phi_r=\arg[r^s]$ associated with the complex reflection coefficient $r^s$. To analyze the effect of Kerr nonlinearity $K$, we plot the reflection magnitude $|r^s|$ and normalized GHS $S_r/\lambda$ as functions of the probe incidence angle $\theta_i~(\mathrm{rad})$ in Figs.~\ref{fig4}(a) and (b), respectively. Figure~\ref{fig4}(a) shows that the reflection dips occur at nearly the same incidence angles for $K=0$ and $K=0.01\omega_m$, but become more pronounced in the presence of Kerr nonlinearity. As shown in Fig.~\ref{fig4}(b), the corresponding GHS exhibits three pronounced peaks near these reflection dips. In particular, the GHS is relatively small for $K=0$ (green curves), whereas it increases substantially for $K=0.01\omega_m$ (red curves). This enhancement arises from the Kerr-induced modification of the effective optical susceptibility, which sharpens the angular dependence of the reflection phase and consequently enhances the GHS at resonance.

To further examine the influence of Kerr nonlinearity on the GHS, we consider three increasing Kerr coefficients, $K=10^{-4}\omega_m$, $10^{-3}\omega_m$, and $10^{-2}\omega_m$, as shown in Fig.~\ref{fig5}. The GHS peaks increase substantially with $K$: the largest GHS is obtained for $K=10^{-2}\omega_m$, followed by $K=10^{-3}\omega_m$ and $K=10^{-4}\omega_m$, whereas the peak positions remain nearly unchanged. This enhancement is accompanied by a reduction in the steady-state intracavity photon number $n_s$ from $1.5\times10^4$ to $6.4\times10^3$ and $1.8\times10^3$, respectively, which modifies the effective susceptibility $\chi_{\mathrm{eff}}$ and consequently alters the reflection response. These results demonstrate that Kerr nonlinearity provides an effective means of enhancing the GHS while maintaining nearly unchanged angular peak positions.
\begin{figure*}
\centering
\includegraphics[width=0.98\linewidth]{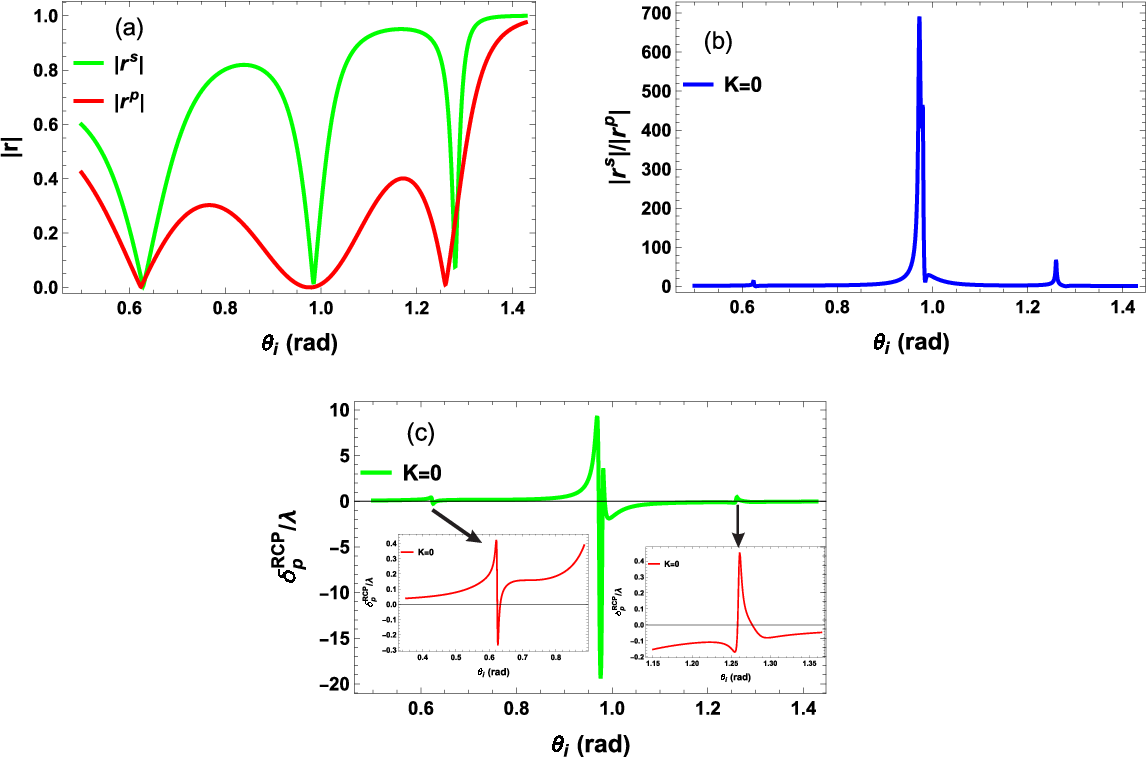}
\caption{(a) Magnitudes of the reflection coefficients $|r^{s}|$  and $|r^{p}|$, (b) their ratio $|r^{s}|/|r^{p}|$ and (c) normalized PSHE $\delta^{\mathrm{RCP}}_{p}/\lambda$ versus incident angle $\theta_{i}$ (rad) for $K= 0$ at zero probe detuning ($\delta=0$). The insets in (c) provide magnified views of $\delta^{\mathrm{RCP}}_{p}/\lambda$ versus $\theta_{i}$. All other parameters match those in Fig.~\ref{fig4}.}
\label{fig8}
\end{figure*}

Next, we investigate the influence of the mechanical oscillator frequency $\omega_m$ on the normalized GHS $S_r/\lambda$ as a function of the incidence angle in the absence and presence of Kerr nonlinearity. Figure~\ref{fig6}(a) shows that, for $K=0$, the GHS profiles exhibit negligible variation as $\omega_m/2\pi$ increases from $5$ to $10$ and $15~\mathrm{MHz}$. By contrast, for $K=0.01\omega_m$, the GHS peaks decrease progressively with increasing mechanical frequency, as shown in Fig.~\ref{fig6}(b), while their angular positions remain nearly unchanged. This contrasting behavior reveals that Kerr nonlinearity makes the GHS magnitude considerably more sensitive to the mechanical frequency, providing an additional degree of control over the lateral beam displacement.

Finally, we analyze the effect of driving-field power $P_d$ on the normalized GHS $S_r/\lambda$ as a function of the incidence angle $\theta_i$ for $K=0$ and $K=0.01\omega_m$, as shown in Figs.~\ref{fig7}(a) and (b), respectively. For $K=0$, increasing $P_d$ from $1$ to $3$ and $5~\mathrm{mW}$ produces almost no change in the GHS magnitude. In contrast, for $K=0.01\omega_m$, the GHS peaks increase significantly with increasing driving power, owing to the Kerr-induced modification of the effective optical susceptibility and the resulting enhancement of the angular variation of the reflection phase. Notably, the peak positions remain essentially unchanged, indicating that Kerr nonlinearity primarily controls the magnitude rather than the angular location of the GHS peaks.
\begin{figure*}
\centering
\includegraphics[width=0.98\linewidth]{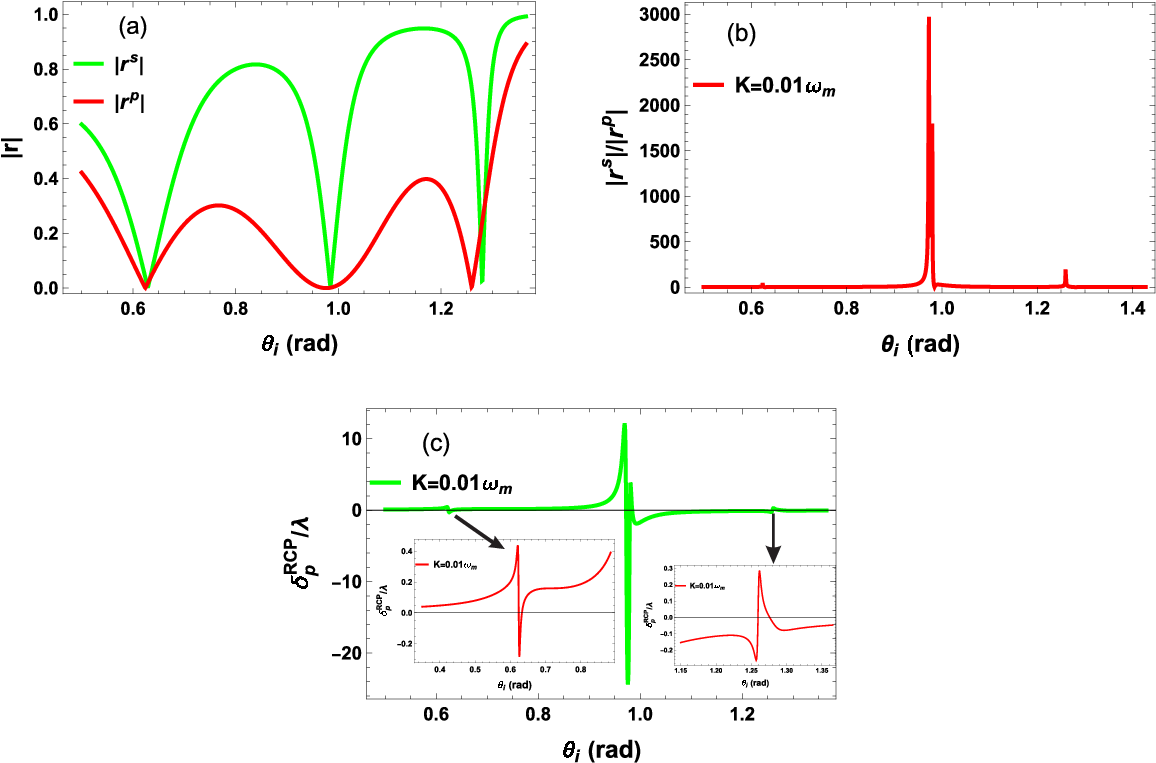}
\caption{(a) Magnitudes of the TE- and TM-polarized reflection coefficients $|r^{s}|$ and $|r^{p}|$ respectively; (b) their ratio $|r^{s}|/|r^{p}|$; and (c) normalized PSHE $\delta^{\mathrm{RCP}}_{p}/\lambda$ as functions of the incident angle $\theta_{i}$ for $K=0.01\omega_m$ at zero probe detuning ($\delta=0$). The insets show $\delta^{\mathrm{RCP}}_{p}/\lambda$ versus $\theta_{i}$ on a magnified scale. All other parameters are the same as those in Fig.~\ref{fig4}.}
\label{fig9}
\end{figure*}

\subsection{PSHE With and Without Kerr Nonlinearity}
Building on the above analysis of the effective optical susceptibility of the COM layer, we investigate its influence on the PSHE through transverse spin-dependent shifts in the reflected beam. Equation~(\ref{PSHE}) describes the transverse displacements of the RCP and LCP components, denoted by $\delta_p^{\mathrm{RCP}}$ and $\delta_p^{\mathrm{LCP}}$, respectively. Owing to spin symmetry, these components experience equal-magnitude shifts in opposite directions. Therefore, considering only the RCP component is sufficient to characterize the PSHE.

Equation~(\ref{PSHE}) further shows that the transverse shift depends on the TE- and TM-polarized Fresnel reflection magnitudes, $|r^s|$ and $|r^p|$, respectively, as well as their ratio $|r^s|/|r^p|$. We therefore first examine their angular dependence and then investigate the normalized PSHE $\delta_p^{\mathrm{RCP}}/\lambda$ as a function of the probe incidence angle $\theta_i$ in the absence of the Kerr nonlinearity $K=0$.

Figure~\ref{fig8}(a) shows the angular dependence of $|r^{s}|$ and $|r^{p}|$. The $|r^{s}|$ (green curve) initially decreases with increasing incidence angle, reaching a minimum near $\theta_i\approx0.629~\mathrm{rad}$, then rises rapidly to a local maximum near $0.844~\mathrm{rad}$ before falling to a second minimum around $0.985~\mathrm{rad}$. Beyond this point, $|r^{s}|$ increases again before dropping to a third minimum near $1.28~\mathrm{rad}$, and then rises toward unity as $\theta_i$ approaches $\pi/2$, indicating nearly total TE reflection at grazing incidence. The $|r^{p}|$ (red curve) exhibits a distinct angular dependence. At normal incidence, $|r^{s}|$ and $|r^{p}|$ are equal. As $\theta_i$ increases, $|r^{p}|$ decreases to a minimum near $0.624~\mathrm{rad}$, rises slightly, and then drops to zero at the Brewster angle $\theta_B\approx0.969\text{--}0.984~\mathrm{rad}$. Beyond the Brewster angle, $|r^{p}|$ increases to a local maximum near $1.170~\mathrm{rad}$ and subsequently decreases to another minimum around $1.259~\mathrm{rad}$ before reaching unity. These contrasting angular responses demonstrate the polarization-dependent reflection properties of the three-layer cavity structure.

The angular dependences of $|r^{s}|$ and $|r^{p}|$ determine their ratio $|r^{s}|/|r^{p}|$, which provides a useful measure of the relative reflection amplitudes of the two polarization components. In particular, the transverse shift is enhanced when $|r^{s}|/|r^{p}|>1$. Figure~\ref{fig8}(b) illustrates the angular variation of this ratio at zero probe detuning ($\delta=0$), where the difference between the reflection responses of the two polarization modes is expected to be most pronounced. We observe three ratio peaks, at $\theta_i\approx0.624$, $0.975$, and $1.259~\mathrm{rad}$. In particular, the ratio increases sharply near the Brewster angle $\theta_B\approx0.975~\mathrm{rad}$. Consequently, the ratio becomes strongly enhanced in this angular region, highlighting the pronounced polarization contrast of the reflected field.
\begin{figure}
\includegraphics[width=0.95\linewidth]{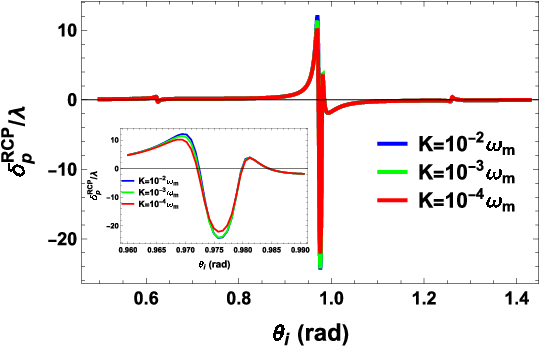}
\caption{Normalized PSHE $\delta_p^{\mathrm{RCP}}/\lambda$ versus probe incidence angle $\theta_i$ for three Kerr nonlinearities: $K=10^{-4}\omega_m$, $10^{-3}\omega_m$, and $10^{-2}\omega_m$. The inset shows a magnified view of $\delta^{\mathrm{RCP}}_{p}/\lambda$ versus $\theta_{i}$. The remaining parameters are as in Fig.~\ref{fig4}.}
\label{fig10}
\end{figure}

We next investigate the normalized transverse shift $\delta_p^{\mathrm{RCP}}/\lambda$ of the reflected RCP component as a function of the incidence angle $\theta_i$ at zero probe detuning ($\delta=0$) and in the absence of Kerr nonlinearity ($K=0$), as shown in Fig.~\ref{fig8}(c). A pronounced negative PSHE of $\delta_p^{\mathrm{RCP}}/\lambda=-19.42$ occurs near $\theta_i\approx0.975~\mathrm{rad}$, close to the angular position at which the reflection-amplitude ratio $|r^{s}|/|r^{p}|$ reaches its maximum. This pronounced shift is associated with the strong polarization contrast in the reflected field, particularly the suppression of the TM reflection amplitude relative to the TE component. The left inset of Fig.~\ref{fig8}(c) reveals a considerably smaller shift of $\delta_p^{\mathrm{RCP}}/\lambda=0.42$ near $\theta_i\approx0.624~\mathrm{rad}$. Similarly, the right inset shows a shift of $\delta_p^{\mathrm{RCP}}/\lambda=0.45$ near $\theta_i\approx1.259~\mathrm{rad}$. These results illustrate the strong angular dependence of the PSHE and its association with the polarization-dependent reflection response of the cavity structure.

To elucidate the role of Kerr nonlinearity in enhancing and controlling the PSHE, we now consider the case $K=0.01\omega_m$ and examine its influence on the reflection amplitudes $|r^{s}|$ and $|r^{p}|$, their ratio $|r^{s}|/|r^{p}|$, and the resulting PSHE $\delta_p^{\mathrm{RCP}}/\lambda$, as shown in Figs.~\ref{fig9}(a)–(c). The angular profiles of the reflection amplitudes retain the overall features observed in the Kerr-free case, although their variations become more pronounced, leading to an increased polarization contrast. As shown in Fig.~\ref{fig9}(b), the reflection-amplitude ratio increases markedly, reaching approximately $3000$, which is substantially larger than its maximum in the absence of Kerr nonlinearity [Fig.~\ref{fig8}(b)]. This enhanced polarization contrast is accompanied by a larger-magnitude negative PSHE, reaching $\delta_p^{\mathrm{RCP}}/\lambda=-24.4$ [Fig.~\ref{fig9}(c)]. The inset features, however, exhibit different responses to Kerr nonlinearity. The left inset shows a slight enhancement of the PSHE peak, from $\delta_p^{\mathrm{RCP}}/\lambda=0.42$ to $0.44$ at $\theta_i\approx0.624~\mathrm{rad}$, whereas the right inset shows a reduction to $0.29$ at $\theta_i\approx1.259~\mathrm{rad}$. These results demonstrate that Kerr nonlinearity enables angle-dependent control of the PSHE, enhancing the main negative transverse shift while modifying the secondary features differently.

\begin{figure*}
\begin{center}
\includegraphics[width=8cm]{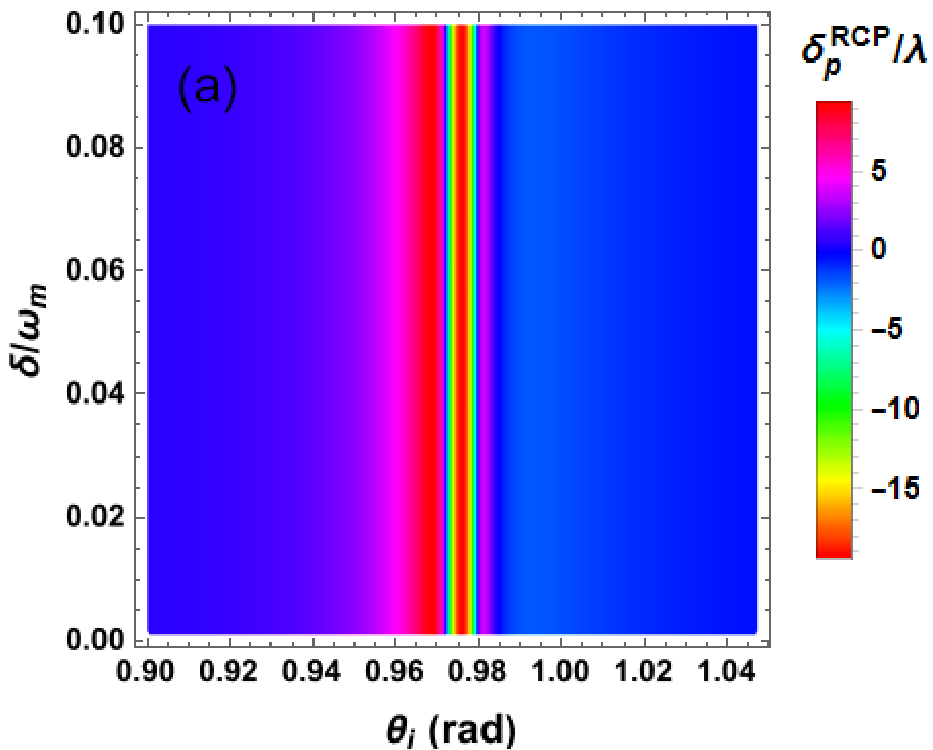}
\includegraphics[width=8cm]{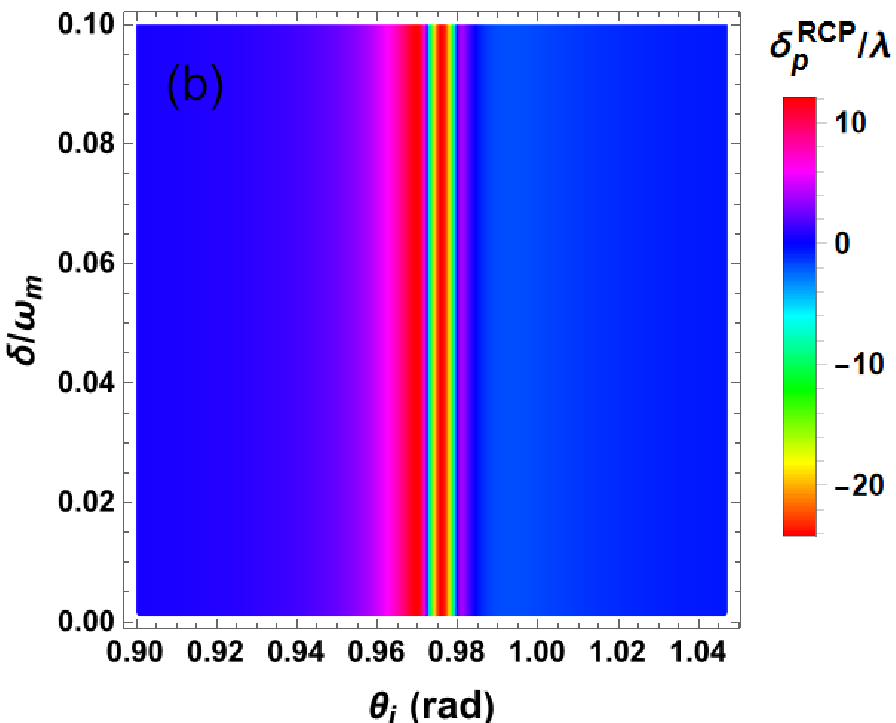}
\caption{Contour plots of the normalized PSHE shift $\delta^{\mathrm{RCP}}_{p}/\lambda$ as a function of the probe-field incident angle $\theta_i$ and normalized probe detuning $\delta/\omega_m$ for (a) $K=0$ and (b) $K=0.01\omega_m$. Other parameters are as in Fig.~\ref{fig4}.}
\label{fig11}
\end{center}
\end{figure*}
\begin{figure*}
\begin{center}
\includegraphics[width=8cm]{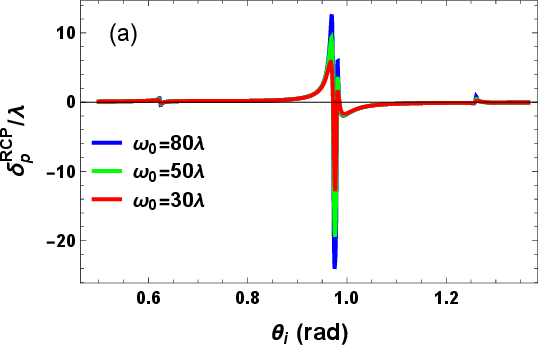}
\includegraphics[width=8cm]{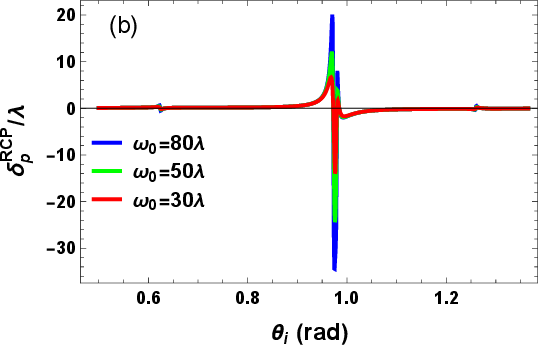}
\caption{Normalized PSHE $\delta_{p}^{\mathrm{RCP}}/\lambda$ versus incident angle $\theta_i$ for three beam waists, $\omega_0=30\lambda$, $50\lambda$, and $80\lambda$, at (a) $K=0$ and (b) $K=0.01\omega_m$. Other parameters are the same as those in Fig.~\ref{fig4}.}
\label{fig12}
\end{center}
\end{figure*}

To gain further insight into the role of Kerr nonlinearity in enhancing the PSHE, we compare the spin-dependent transverse shifts for different values of the Kerr coefficient. Figure~\ref{fig10} shows the corresponding PSHE profiles for $K=10^{-4}\omega_m$, $10^{-3}\omega_m$, and $10^{-2}\omega_m$. The magnitude of the PSHE increases progressively with $K$, reaching its largest value at $K=10^{-2}\omega_m$, followed by $10^{-3}\omega_m$ and $10^{-4}\omega_m$. Despite this enhancement, the peak positions remain unchanged. These results demonstrate that increasing the Kerr coefficient enhances the spin-dependent transverse displacement of the reflected probe beam while preserving its angular positions, thereby offering an effective means of controlling the PSHE in a bare COM system.

Next, we analyze the contour maps of the normalized PSHE $\delta_{p}^{\mathrm{RCP}}/\lambda$ as functions of the incident angle $\theta_i$ and normalized probe detuning $\delta/\omega_m$ as shown in Fig.~\ref{fig11}. Panels (a) and (b) correspond to $K=0$ and $K=0.01\omega_m$, respectively. Both cases exhibit pronounced angular dependence with sharp variations around $\theta_i\approx 0.95$--$0.985$ rad. The introduction of Kerr nonlinearity enhances both positive and negative transverse shifts~[Fig.~\ref{fig11}(b)]. This enhancement arises from Kerr-induced modifications to the effective cavity response and the resulting polarization-dependent reflection characteristics. These results further support the physical interpretation of the PSHE in the presence of Kerr nonlinearity.

Finally, we examine the dependence of the normalized PSHE $\delta_{p}^{\mathrm{RCP}}/\lambda$ on the beam waist $\omega_0$ and incident angle $\theta_i$, both without and with Kerr nonlinearity. Figures~\ref{fig12}(a) and (b) show the PSHE as a function of $\theta_i$ for $K=0$ and $K=0.01\omega_m$, respectively, with $\omega_0=30\lambda$, $50\lambda$, and $80\lambda$. In both cases, the PSHE increases gradually as the beam waist increases from $30\lambda$ to $80\lambda$. For the smaller beam waist, the PSHE exhibits a relatively smaller magnitude due to the tighter spatial confinement of the incident beam, which limits the transverse separation of opposite-helicity components. Increasing the beam waist broadens the spatial distribution of the beam, allowing greater transverse separation between these components and consequently enhancing the PSHE.

\section{Conclusion}
In conclusion, we have investigated Kerr-assisted enhancement and control of the GHS and PSHE in a unified COM system using a common set of experimentally feasible parameters. Our results demonstrate that Kerr nonlinearity substantially modifies the effective optical response of the cavity and consequently alters its resonance characteristics and polarization-dependent reflection properties. In particular, Kerr-induced changes in the steady-state intracavity photon population modify the effective susceptibility and enhance the angular sensitivity of the reflection phase, leading to a pronounced enhancement of the GHS. We also establish that the magnitude of the GHS can be tuned by varying the Kerr coefficient and key operating parameters such as the mechanical resonance frequency and driving power.

For the PSHE, Kerr-induced modifications to the TE- and TM-polarized reflection coefficients increase their disparity and consequently enhance the spin-dependent transverse displacement. The PSHE increases with the Kerr coefficient while the principal angular positions of its peaks remain nearly unchanged. The contour analysis further reveals an enhancement of both positive and negative transverse shifts. Moreover, increasing the incident beam waist enhances the PSHE in both the linear and Kerr-nonlinear regimes. Overall, these findings establish Kerr nonlinearity as an effective means of controlling and enhancing longitudinal and transverse beam shifts in COM systems and highlight its potential for tunable beam manipulation in nonlinear cavity-based photonic devices.

The feasibility of Kerr-assisted optomechanical interactions has been experimentally demonstrated in a Fabry--Pérot cavity containing a movable mirror and a nonlinear optical crystal~\cite{Otabe2024}. In this system, phase-mismatched cascaded second-order nonlinear processes generate an effective Kerr response, enhancing the optical spring constant by a factor of $1.6\pm0.1$ relative to the linear-theory prediction. This result provides an experimental basis for incorporating Kerr nonlinearity into COM systems. Moreover, the parameter values adopted in our analysis are representative of experimentally accessible COM regimes. Although the specific configuration considered here and the associated GHS and PSHE measurements have yet to be experimentally demonstrated, the resulting reflected-beam displacements can be detected using position-sensitive detectors or CCD cameras~\cite{Santana2018}.
\\
\section*{Acknowledgement}
We acknowledge the financial support from the NSFC under Grant No. 12674335.\\

\section*{references}
%

\end{document}